\documentclass[conference]{IEEEtran}
\IEEEoverridecommandlockouts

\usepackage{cite}
\usepackage{amsmath,amssymb,amsfonts}
\usepackage[ruled,vlined]{algorithm2e}
\SetKwFor{ParForEach}{foreach}{do in parallel}{endfch}
\usepackage{graphicx}
\usepackage{textcomp}
\usepackage{xcolor}
\usepackage{colortbl}
\usepackage{booktabs}
\usepackage{multirow}
\usepackage{stfloats}
\usepackage{hyperref}

\usepackage{orcidlink}
\def\BibTeX{{\rm B\kern-.05em{\sc i\kern-.025em b}\kern-.08em
    T\kern-.1667em\lower.7ex\hbox{E}\kern-.125emX}}
\begin{document}

\title{GEM: Revisiting GPU-Accelerated Edge-Centric Subgraph Matching on Large Graphs}

\author{
  Chengxiu Zheng$^{1}$\,\orcidlink{0009-0000-9698-3440},
  Yu Gu$^{1*}$\,\orcidlink{orcid.org/0000-0001-7422-6254},
  Zhigang Wang\thanks{* Corresponding authors. }$^{2*}$\,\orcidlink{0000-0001-9582-1191},
  Jianpeng Wei$^{1}$\,\orcidlink{0009-0005-5631-6412},
  Ge Yu$^{1}$\,\orcidlink{0000-0002-3171-8889}  
\vspace{1.8mm}
\\
\fontsize{10}{10}\selectfont\itshape
$^{1}$ Northeastern University, School of Computer Science and Engineering, China\\
$^{2}$Guangzhou University, the Cyberspace Institute of Advanced Technology, China\\
\vspace{1.8mm}
\fontsize{9}{9}\selectfont\ttfamily\upshape
$^1$zhengcx@mails.neu.edu.cn, \{guyu,yuge\}@mail.neu.edu.cn, 2310745@stu.neu.edu.cn, \\
$^2$wangzhigang@gzhu.edu.cn \\
}

\maketitle
\thispagestyle{plain}
\pagestyle{plain}

\begin{abstract}
Subgraph matching is a fundamental graph analytic operation with numerous applications. GPUs offer massive parallelism to accelerate this NP-hard problem. Recent efforts adopt DFS-based implementations to mitigate memory bottlenecks, but at the cost of underutilizing GPU resources. Our investigation reveals that real-world query graphs typically contain only a few vertices and edges, mbaking memory constraints less critical. This observation motivates a revisit of BFS-based matching, which naturally fits GPU hardware features yet still suffers from redundant memory accesses. Following the BFS paradigm, this paper proposes GEM, an efficient GPU-based edge-centric subgraph matching framework. GEM introduces a mask-based output materialization policy that uses bitmaps to record probing results in a single pass and leverages prefix scans instead of atomic operations for position computation. It further employs label-aware injectivity check, allowing partial candidates to skip explicit checks and enabling batched mapping writes. To improve scalability on large data graphs, GEM derives a pruning-prioritized matching order to reduce peak memory consumption and replaces the original data graph with compact edge indices for additional memory reduction. 
Experiments in both in-memory and out-of-core settings show that GEM outperforms state-of-the-art GPU baselines, achieving speedups up to 16.9$\times$ and 29.11$\times$, respectively.

\end{abstract}


\section{Introduction}
\label{sec:introduction}

The goal of subgraph matching is to find all subgraphs in a data graph $G_D$ that are isomorphic to a given query graph $G_Q$. This fundamental graph algorithm has been widely applied in real-world scenarios, including biological network analysis~\cite{AppBio1}, knowledge graph querying~\cite{AppKG1}, and Graph-based Structural Retrieval-Augmented Generation (GraphRAG)~\cite{graphrag1}. 
Typically, subgraph matching follows a $\textit{filtering-join}$ framework, where a filtering phase first identifies candidate vertices (or edges) in the data graph $G_D$ for query vertices (or edges) in $G_Q$, and a subsequent join phase incrementally combines these candidates to enumerate valid matches. Notably, injectivity is a necessary condition for isomorphism, i.e., two distinct data vertices in $V_D$ cannot be mapped to the same query vertex in $V_Q$. This pipeline continues until all query edges have been picked and examined, which makes subgraph matching a well-known NP-hard problem~\cite{NP-hard} with the $O(|V_D|^{|V_Q|})$ complexity.

On the other hand, GPUs with massive thread parallelism can provide sufficient compute power to accelerate subgraph matching.
Early methods are designed as BFS style computation because it naturally fits the SIMT hardware features of GPUs. 
These methods requires the memory of $O(|V_D|^{|V_Q|})$ complexity to store the intermediate results for iterative extensions.
Recent studies thereby emphasize memory-scalability under the hypothesis that query graphs might contain many vertices and exhibit complex edge relationships. DFS implementations and BFS-DFS variants~\cite{STMatch, TDFS, cuTS, EGSM} are then proposed to mitigate the severe challenge of limited GPU device memory. However, the irregular control flow and load imbalance inherent in DFS-based matching operations lead to underutilization of compute power, which are main challenges in recent studies. 

Different from the hypothesis underlying DFS-based subgraph matching, our investigation reveals that the majority of query graphs in practice contain only a few edges~\cite{Survey2020, Survey2024, SPARQLLogs2017}. For example, in SPARQL and knowledge graph query logs, 90\% of queries contain fewer than six triples (edges)~\cite{SPARQLLogs2011}. Such query graphs are common across many applications, including motif discovery~\cite{moti-graph1, moti-graph2}, biological analysis~\cite{moti-bio1, moti-bio2} and short path queries in fraud detection~\cite{moti-eco1}. Furthermore, in recent GraphRAG systems, text is typically modeled as a query graph with at most six vertices for retrieval from a knowledge graph~\cite{graphrag1, graphrag2}. Given the space complexity of $O(|V_D|^{|V_Q|})$, the memory limitation is no longer the performance bottleneck under such small query graphs, and the memory savings offered by DFS become marginal. Motivated by the observations, this paper revisits BFS-based subgraph matching. 

Although BFS-based methods are friendly to GPU architectures, most existing implementations are engineering-driven and straightforward. Our tests show that their efficiency remains far from ideal due to redundant memory access. The main reason is that conventional implementations typically follow a two-step mechanism~\cite{GpSM}. They access each candidate edge twice---first to count for allocating memory resources and then to materialize the intermediate data. In addition, as a necessary condition for isomorphism, injectivity check is performed via a full scan over the mapped vertices for each candidate. Both factors lead to redundant data access.



Notably, there exist two branches of BFS-based subgraph matching, namely vertex-centric and edge-centric. Existing studies have shown that the vertex-centric approach suffers from workload imbalance due to coarse-grained task assignment~\cite{GSI}. Accordingly, this paper adopts the edge-centric branch and proposes GEM, an efficient \underline{G}PU-based \underline{E}dge-centric subgraph \underline{M}atching framework.

To reduce redundant data access, GEM employs a novel mask-based output materialization policy. It uses bitmaps to record the probing results and allocate memory, and then reuses them during materialization, thereby reducing the number of data accesses to a single pass. Moreover, bitmaps allow GEM to compute materialization positions via efficient exclusive prefix scans instead of expensive atomic operations.

However, a straightforward bitmap incurs $O(|V_{D}|)$ space costs, which remains impractical for the large-scale data graph. We leverage the inherent sparsity of the bitmap, and then propose a space-efficient two-level masking scheme. It extracts a partial bitmap comprising only the set bits, accompanied by an offset indicating its corresponding segment.



Furthermore, GEM performs label-aware injectivity check to optimize data access during the extension phase of the join step. In the extension search process, when a new vertex is to be mapped, conventional check compares the candidate vertex with all already mapped vertices. However, based on our observations, under label-preserving matching, a candidate whose label differs from all previously mapped query vertices cannot violate injectivity. Such candidates can therefore skip explicit injectivity check. This enables batched copying of new mappings, rather than per-mapping probe-check-write processing, which reduces the cost of data accesses. 
Usually, BFS methods are implemented as a pipeline of kernels, therefore our design adopts a loop-of-kernels execution strategy, performing the label pre-check prior to each extension kernel. That is architected for GPU compatibility.


In addition, GEM also focuses on improving data graph scalability, as the space consumption of intermediate results can still be substantial, particularly when operating on a large data graph $G_D$. 
First, we prioritize the matching operations that decrease peak memory usage. This order is obtained from the reversed $k$-degeneracy sequence, a concept from classical graph theory. 
We provide a theoretical analysis to determine the preferred $k$ value. For vertices whose degrees do not satisfy the $k$ constraint, we further propose a degree-based heuristic solution. 
Second, when the data graph $G_D$ exceeds the capacity of GPU device memory, we construct candidate-edge indices in host CPU memory and then load into the GPU only those indices, that enables join operations without accessing the original $G_D$, to significantly reduce space requirements. Even when $G_D$ fits in device memory, this memory-efficient index replacement strategy can still work well. 
Recall that the memory footprint of our offset-bitmap separation is then bounded by the size of the candidate-edge index. Moreover, the index replacement policy can be efficiently executed through a single host-to-device data transfer prior to the join phase, eliminating expensive frequent CPU-GPU coordination. 

The main contributions of this work are as follows.
\begin{itemize}
\item We revisit the GPU-friendly BFS-based paradigm under small query graphs and identify output materialization and injectivity check as two optimization anchors that memory-conscious DFS-based designs must leave untouched. Following this insight, we propose GEM, an edge-centric GPU subgraph matching method that mitigates redundant data accesses through a novel two-level mask-based materialization strategy and a host-resolved label-aware injectivity check, thereby improving compute utilization.
\item We propose a query-edge ordering strategy that prioritizes pruning to guide the matching execution, and devise an index-only join implementation that operates without accessing the original large-scale data graph. Together, these techniques substantially reduce memory consumption.
\item We conduct extensive experiments in both in-memory and out-of-core settings on real-world and synthetic datasets. The results demonstrate that GEM outperforms state-of-the-art GPU baselines, achieving speedups of up to 16.9$\times$ and 29.11$\times$, respectively.
\end{itemize}

Below, Section~\ref{sec:preliminaries} introduces basic knowledge on subgraph matching. 
Section~\ref{sec:related} compares GEM with related GPU subgraph matching methods.
Section~\ref{sec:design} discusses the detailed design of GEM, including overview, data structure, filtering rules, pruning-prioritized ordering and optimizations. 
Section~\ref{sec:scale} discusses the out-of-core execution of GEM. 
Section~\ref{sec:experiments} presents the experimental study over baselines.
Finally, section~\ref{sec:conclusion} concludes this paper.

\section{Preliminaries}
\label{sec:preliminaries}

\subsection{Subgraph Matching}
We define a graph $G$ as a 3-tuple $G = \{V_G, E_G, L\}$, where $V_G (E_G)$ denotes the vertex (edge) set, and $L: V_G \rightarrow \Sigma$ maps vertices to labels. We study subgraph matching on undirected vertex-labeled graphs, but our work can be extended to directed or edge-labeled graphs easily (See \ref{ext}). We use graph isomorphism as the matching semantics and it is defined as follows.

\textit{Definition. 1} \textbf{\textit{Graph Isomorphism.}} Given two graphs $G_1$ and $G_2$, $G_1$ is isomorphic to $G_2$ if there exists an injective function $M: V_{G_1} \to V_{G_2}$ such that: $\forall v \in V_{G_1}, L(v) = L(M(v))$ and $\forall e = \langle u, v \rangle \in E_{G_1}, M(e) = \langle M(u), M(v) \rangle \in E_{G_2}$.

Given a data graph $G_D=(V_D, E_D, L)$ and a query graph $G_Q=(V_Q, E_Q, L)$, whose vertices and edges are called data and query vertices (edges) respectively, subgraph matching finds the set $\mathcal{M}$ of all matches, i.e., subgraphs of $G_D$ isomorphic to $G_Q$. A match $M \in \mathcal{M}$ is a tuple of length $|V_Q|$ whose elements are pairs of vertices $(u,v)$, and $M[u]$ denotes the data vertex $v$ mapped to the query vertex $u$. A tuple that is not yet a complete match is called a partial match, or interchangeably an intermediate result. $\mathit{Can}(u)$ is a set of data vertices, denoting the candidate vertices of $u$, and $\mathit{Can}(e)$ is a set of data edges, denoting the candidate edges of a query edge $e$. The latter is also called the \textit{index} in this paper. Finally, $N(u)$, $d(u)$ and $L(u)$ are the neighbor set, degree and label of a vertex $u$, and its neighbor label frequency $\mathit{NLF}(u)$ is the vector counting how many neighbors $u$ has of each label.

\subsection{GPU Subgraph Matching Flow}
GPU subgraph matching methods typically follow a \textit{filtering-join} flow. Filtering prunes the search space with vertex-local attributes such as labels and degrees, known as label-degree filtering (LDF), and optionally with neighbor-based rules. It leaves a candidate vertex set $\mathit{Can}(u)$ for each query vertex $u$, from which some methods including GEM further build a candidate edge set $\mathit{Can}(e)$ for each query edge $e$. 
Many methods then decide the order in which query vertices or edges are processed, either statically before the join or dynamically during it, since the order determines how large the intermediate results grow. The join phase, also called enumeration, finally combines compatible candidate vertices or edges into full matches. It is usually the most time-consuming phase and therefore the main focus of GPU subgraph matching research.

\section{Related Work}
\label{sec:related}
The subgraph matching problem was first studied by Ullmann~\cite{Ullmann}. After that, many CPU-based approaches have been proposed to accelerate matching~\cite{CFL,Turboiso,CECI,MAVIS,BICE,DPiso,IVE,VF2++,VEQ,Decomp24,BOSX,Dryadic,Exploiting,RM,Eff,BEE}. Researchers have also adopted GPUs to further improve performance. 
GEM revisits the edge-centric BFS works and we extend it to out-of-core execution with the same join engine. 
Generally, we divide the methods into four categories and discuss them below. 


\noindent\textbf{\textit{BFS-based Subgraph Matching on GPU.}}
Early GPU methods adopted BFS-style join to exploit massive GPU parallelism. Both GpSM~\cite{GpSM} and GunRock~\cite{GunRock} are edge-centric BFS methods, and they use a two-step output scheme to materialize the result. The two-step output scheme needs to probe candidate edges once to count for allocating memory, then again for materialization, which introduces redundant memory access. 
GSI~\cite{GSI} avoids the two-step output scheme through prediction-based allocation, but its upper-bound prediction relies on edge labels, which are not always available.

\noindent\textbf{\textit{DFS-based Subgraph Matching on GPU.}}
More recent GPU subgraph matching methods are DFS-based or BFS-DFS hybrid to control device-memory consumption. STMatch~\cite{STMatch} and T-DFS~\cite{TDFS} are pure DFS methods, while cuTS~\cite{cuTS} and EGSM~\cite{EGSM} are hybrid. They first generate enough intermediate results with BFS-style join as initial tasks and then conduct a multi-head DFS-style search. 
DFS is applied or combined to support large query graphs, but it has inherent issues such as significant load imbalance and GPU underutilization. It also requires expensive intersection operations on the data graph and candidate sets to validate matches, causing substantial warp divergence and introducing frequent memory access.

\noindent\textbf{\textit{WCOJ-based Subgraph Matching on GPU.}}
WCOJ (Worst-Case Optimal Join) has been adopted in recent GPU-based subgraph matching methods to improve theoretical efficiency by typically performing multiway join~\cite{cuMatch,ALFTJ}. However, its effectiveness on GPUs is often limited by irregular memory access patterns, workload imbalance caused by skewed graph structures, and the warp underutilization.
Moreover, due to the inherent nature of intersection, GPUs get more and more underutilized as the join proceeds, because the more intersections performed, the smaller the candidate sets become, and the less parallelism is available. In this paper, we do not compare with WCOJ methods since they focus on multi-way equi-join, which adopts homomorphism semantics rather than isomorphism in subgraph matching.

\noindent\textbf{\textit{Out-of-Core GPU Subgraph Matching.}}
If the data graph exceeds GPU memory, existing work typically relies on out-of-core execution to retain GPU acceleration. Partition-based methods (PBE~\cite{PBE}) divide the graph into GPU-manageable pieces, but matching across partitions introduces substantial coordination overhead. UVM-based approaches~\cite{Chenjing} use CUDA Unified Virtual Memory during the join phase to handle large graphs transparently, yet page faults and data migration can become a major source of overhead. View-based systems (VSGM~\cite{VSGM}) preconstruct $k$-hop views and pack them into bins to reduce on-demand transfers; however, they still require bin-level CPU--GPU transfers during execution. SGSI~\cite{SGSI} uses edge labels to build a PCSR-based partitioned representation, but it likewise depends on repeated host-device communication, including streaming graph fragments to the GPU and exchanging intermediate results across iterations.

\section{GEM Design}
\label{sec:design}

\subsection{Overview}

\begin{figure}[t]
  \centering
  \includegraphics[width=\linewidth]{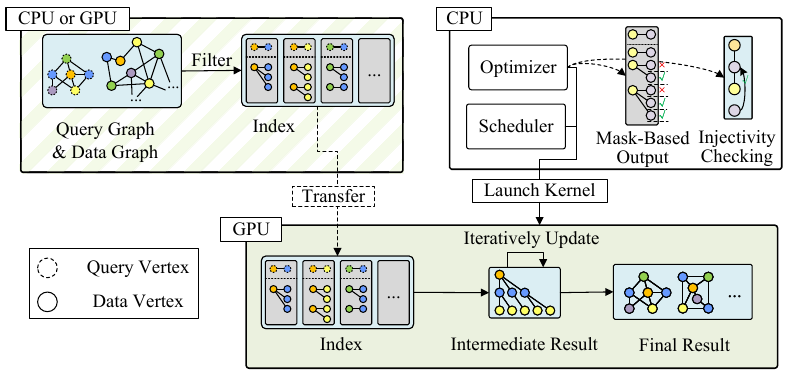}
  \caption{Overview of GEM. Both query graph and data graph are preprocessed either on the CPU or GPU, and the entire join phase is performed on the GPU. Kernels are iteratively launched with optimizations.}
  \label{fig:overview}
\end{figure}

\noindent\textbf{\textit{General Flow.}}
GEM adopts a \textit{filtering-join} framework, illustrated in Fig.~\ref{fig:overview}. At the beginning of the algorithm, GEM decides to run the filtering phase on the GPU or the CPU depending on whether the data graph fits in device memory. Then for each query edge, the filtering phase produces the candidate-edge index (denoted \textit{Index} in the figure) and it will be transferred to the GPU only when the filtering runs on the CPU. The index is the sufficient data source in the join phase, which decouples join execution from the data graph and eliminates repeated CPU--GPU communication.
The join phase then proceeds entirely on the GPU as a sequence of iterations. In each iteration, GEM first dynamically selects a query edge and launches the GPU kernels to join with the optimizations (detailed in~\ref{sec:opt}). Upon completion, the matches are copied back to the host on demand. During the join phase, intermediate results are maintained in a trie that reduces memory consumption, described next.

\noindent\textbf{\textit{Data Structure.}}

Following cuTS~\cite{cuTS}, GEM uses a trie rather than a flat table as the data structure, avoiding the memory blowup caused by the exponential growth of partial matches. 
Each trie node has a pointer pointing upwards to its parent, rather than downwards. There are two reasons for that. 
First, a top-down trie traversal leaves tuple retrieval uncontrolled. But with the backward pointers, every leaf tuple has a unique path to the root, enabling precise per-tuple workload estimation for even warp-level task assignment. 
Second, upward traversal yields naturally coalesced memory accesses, since adjacent leaf tuples share overlapping ancestor paths. 
Note that the first two levels are in fact the candidate-edge index, and specifically, downward pointers are designed for fast lookup because they will be reused in the whole process.  

The following subsections are as follows: \ref{sec:filter}: filtering, \ref{subsec:join}: join, \ref{sec:opt}: optimizations, and \ref{sec:order}: ordering strategies.

\subsection{Filtering Phase}
\label{sec:filter}

Depending on whether the data graph fits in device memory, GEM performs the filtering phase either on the GPU or on the CPU. 
The filtering phase consists of two steps: candidate vertex generation and candidate-edge index construction. 
The first step obtains the candidate vertex set $\mathit{Can}(u)$ for each query vertex $u$, and the second step uses these sets to construct candidate-edge indices.

In the first step, GEM applies lightweight label and degree checks. Given a query vertex $u$ and a data vertex $v$, $v$ is retained as a candidate of $u$ only if $L(v)=L(u)$ and $d(v) \geq d(u)$. GEM then further prunes candidate vertices using neighbor label frequency (NLF) filtering, which is $\mathit{NLF}(u)\preceq\mathit{NLF}(v)$. This rule is based on a necessary condition: if $v$ is a candidate of $u$, then for each label $l$, the number of neighbors of $v$ with label $l$ must be at least the number of neighbors of $u$ with label $l$.

Next, GEM constructs the candidate-edge index $\mathit{Can}(e)$ for each query edge $e = \langle u, u' \rangle$. A data edge $e_D = \langle v, v' \rangle$ belongs to $\mathit{Can}(e)$ if $v \in \mathit{Can}(u)$ and $v' \in \mathit{Can}(u')$. GEM constructs this index by intersecting $N(v)$ with $\mathit{Can}(u')$ for each $v \in \mathit{Can}(u)$. The candidate-edge index is stored in the trie structure described above, with offset pointers and hash tables built for fast access during the join phase. If the index is constructed on the CPU, GEM transfers it to the GPU before the join evaluation begins.

\subsection{Join Phase}
\label{subsec:join}

This section describes the join phase of GEM. In each iteration, GEM selects an unprocessed query edge to perform either an \textit{extension} operation or a \textit{selection} operation, depending on whether the edge introduces a new query vertex. An extension operation grows partial matches to larger substructures, while a selection operation prunes out invalid partial matches by enforcing an adjacency constraint. 

\begin{figure}[t]
  \centering
  \includegraphics[width=\linewidth]{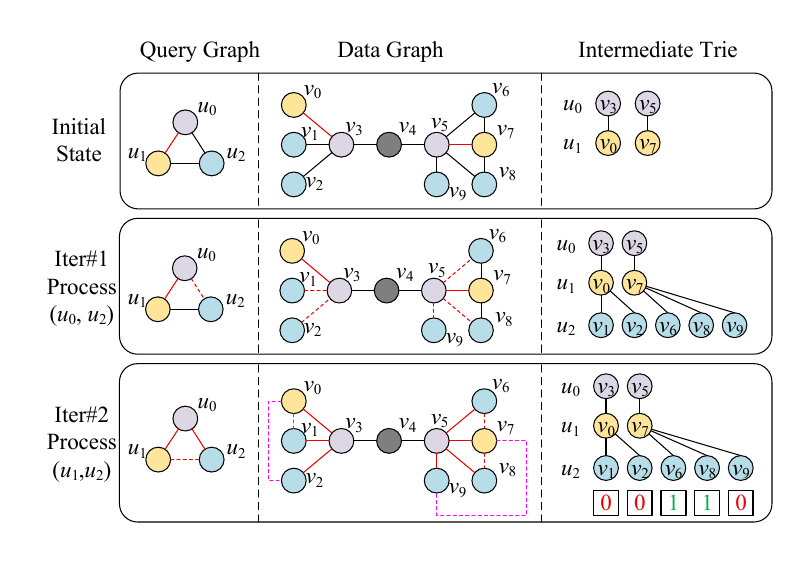}
  \caption{An example of extension and selection operations. Red dotted lines indicate the query edges being processed. Iter\#1 and \#2 represent the extension and selection operations respectively.}
  \label{fig:es_example}
\end{figure}

\noindent\textbf{\textit{Extension Operation.}}
To avoid Cartesian products, we always choose an edge that is adjacent to the current matched substructure $G_H$. When the selected edge shares exactly one endpoint with $G_H$, the step is an extension. Let $e = \langle u, u' \rangle$ be an unprocessed query edge such that $u \in V_H$ and $u' \notin V_H$. The goal is to extend each partial match $M_H \in \mathcal{M}[H]$ with valid candidates of $e$. 
The 2nd level in Fig.~\ref{fig:es_example} illustrates an example of extension. $u_0$ is the shared vertex, and $u_2$ is the new vertex to be mapped. Since $u_0$ is mapped to $v_3$ and $v_5$, we should find candidates of $u_2$ that are adjacent to $v_3$ and $v_5$ in $\mathit{Can}(e)$ to satisfy the isomorphism condition. 

For a partial match $M_H \in \mathcal{M}[H]$ and a candidate-edge entry $M_e$ from $\mathit{Can}(e)$, GEM generates an output only if $M_H[u] = M_e[u]$ and $M_e[u']$ has not already been used in $M_H$. The first condition ensures connectivity to the current partial match, and the second enforces injectivity. Each surviving candidate produces a new tuple $M_{H'}$, where $H' = H \cup \{e\}$, that inherits the assignments in $M_H$ and additionally sets $M_{H'}[u'] = M_e[u']$. This procedure is applied to all tuples in $\mathcal{M}[H]$ and all entries in $\mathit{Can}(e)$.

\noindent\textbf{\textit{Selection Operation.}}
When the selected edge shares both endpoints with the current matched substructure, the step becomes a selection operation. Let $G_H \subset G_Q$ be the current substructure and let $e = \langle u, u' \rangle$ be an unprocessed query edge with $u, u' \in V_H$. In this case, no new query vertex is introduced. Instead, we perform an adjacency validation to remove tuples that violate the adjacency constraint of $e$. 
The 3rd level in Fig.~\ref{fig:es_example} illustrates an example of selection. $u_1$ and $u_2$ are already mapped, and we need to check whether the edge between them exists in $\mathit{Can}(e)$. Therefore we need to check if $M[u_1]$ and $M[u_2]$ in each tuple are connected. In the example, $\langle v_0, v_2 \rangle$ exists in the intermediate trie but does not appear in the data graph (denoted by pink dotted lines), so it means the tuple is invalid and should be filtered out. In contrast, $\langle v_7, v_6 \rangle$ is a valid data edge (denoted by red dotted lines), so the tuple is retained.

This check is necessary when $u$ and $u'$ have been introduced by different earlier extensions, since a partial match $M$ does not automatically guarantee that $\langle M[u], M[u'] \rangle$ is a valid data edge for $e$. GEM therefore tests whether the corresponding data edge exists in $\mathit{Can}(e)$. Instead of searching for $M[u']$ in $N(M[u])$ (or vice versa), GEM uses the precomputed $\mathit{Can}(e)$. Since the candidate-edge index is stored as a hashed trie, GEM first locates $M[u]$ through the hash table and then searches the associated candidate range for $M[u']$. This organization executes the adjacency validation entirely on $\mathit{Can}(e)$, without revisiting the data graph, thereby improving memory locality and reducing unnecessary data movement.

GEM separates adjacency validation from extension to preserve batched and coalesced GPU execution. If adjacency validation were fused into extension, warps would perform validation separately for each expanded tuple, leading to scattered memory accesses. In GEM's extension operation, a warp fetches $k$ tuples and processes them iteratively, whereas in selection, a warp fetches 32 tuples and processes them in parallel. Fusing selection into extension would therefore turn a one-pass memory access into $k$ passes.
Moreover, batched selection allows a warp to share trie data across lanes. For example, when processing a selection edge $e_s = \langle u, u' \rangle$, each thread must traverse upward in the trie to obtain $M[u]$ and $M[u']$. Under GEM's trie layout, contiguous tuples often have identical or contiguous parent nodes, so accesses to each trie level can often be served by a small number of memory transactions and shared across lanes. For these reasons, GEM keeps extension and selection as separate operations.

\subsection{Optimizations}
\label{sec:opt}
We apply several optimizations to further improve the performance of our algorithm, including mask-based output materialization and label-aware injectivity check.

\begin{algorithm}[t]
  \caption{Extension with Mask-Based Output Materialization}
  \label{alg:mask-output}
  \small
  \KwIn{Current intermediate result $\mathcal{M}[H]$, extension edge $e=\langle u,u' \rangle$, candidate-edge index $\mathit{Can}(e)$}
  \KwOut{New trie level for $H' = H \cup \{e\}$}
  \tcp{Phase 1}
  \ParForEach{$M_i \in \mathcal{M}[H]$}{
  $\mathit{Cand}_i \gets \textsc{Probe}(\mathit{Can}(e), M_i[u])$\;
  initialize bitmap $B_i$ over $\mathit{Cand}_i$\;
  \ParForEach{candidate index $j$ in $\mathit{Cand}_i$}{
  \If{$\mathit{Cand}_i[j] \notin M_i$}{
  set bit $j$ in $B_i$\;
  }
  $\mathit{off}_i \gets \textsc{ExclusiveScan}(B_i)$\;
  $s_i \gets \textsc{PopCount}(B_i)$\;
  }
  }
  \tcp{Phase 2}
  $\mathit{base} \gets \textsc{ExclusiveScan}(\{s_i\})$\;
  allocate space for $\sum_i s_i$ output tuples\;
  \tcp{Phase 3}
  \ParForEach{$M_i \in \mathcal{M}[H]$}{
  \ParForEach{set bit $j$ in $B_i$}{
  $p \gets \mathit{base}[i] + \mathit{off}_i[j]$\;
  $\mathit{child}[p] \gets \mathit{Cand}_i[j]$\;
  $\mathit{parent}[p] \gets i$\;
  }
  }
  \Return{the new trie level $(\mathit{child}, \mathit{parent})$}\;
\end{algorithm}

\begin{figure*}[t]
  \centering
  \includegraphics[width=\linewidth]{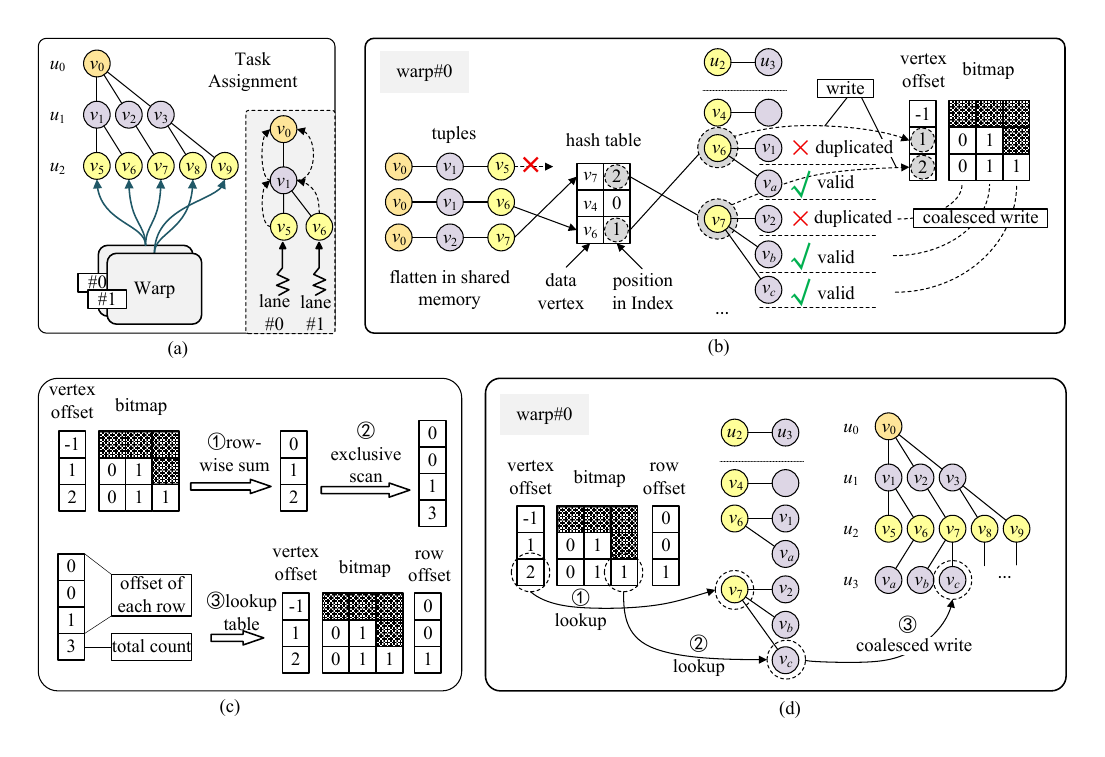}
  \caption{An example of mask-based output materialization. (a) Proper number of tasks are fetched by warps and assigned to lanes. Lanes flatten the trie-shaped intermediate results by climbing up from the trie's bottom level. (b) Each lane probes the hash table and the index accordingly, finally storing the information in the bitmap. (c) A row-wise sum and a global exclusive scan are performed in order to allocate memory and write results in coalesced manner. (d) Lanes can directly append the results to the trie according to the bitmap. }
  \label{fig:mbm}
\end{figure*}

\noindent\textbf{\textit{Mask-Based Output Materialization.}}
\label{subsubsec:two-step-output}
GSI~\cite{GSI} has pointed out that edge-centric BFS algorithms suffer from a two-step output overhead whenever intermediate results must be materialized. In a conventional design, the system first evaluates the join predicate to count how many outputs will be produced, allocates memory accordingly, and then evaluates the same predicate again to materialize the outputs. This repeated probing is wasteful: the second pass revisits exactly the same candidate-edge ranges as the first one. GEM avoids this redundancy by turning the first pass into a mask-construction pass and then using that mask to drive the final write phase.

Algorithm~\ref{alg:mask-output} shows this process for an extension step. The input $\mathcal{M}[H]$ is the current intermediate result on the already matched query substructure $H$, and $e=\langle u,u' \rangle$ is the next extension edge, where $u$ is already in $H$ and $u'$ is the new query vertex to be introduced.

The execution can be understood by following the three phases in order. In Phase 1, GEM processes one input tuple $M_i \in \mathcal{M}[H]$ at a time. The call $\textsc{Probe}(\mathit{Can}(e), M_i[u])$ returns the candidate list $\mathit{Cand}_i$, which stores the candidate data vertices incident with $M_i[u]$. GEM then builds a bitmap $B_i$ over this list: the $j$-th bit is set $\mathrm{iff}$ candidate $\mathit{Cand}_i[j]$ survives the extension test for $M_i$. At this point the bitmap already tells us which candidates survive, how many survive, and in which local order they appear, so there is no need to probe the trie again later.

Phase 2 turns this bitmap information into write positions. GEM first computes $\mathit{off}_i = \textsc{ExclusiveScan}(B_i)$, which gives the tuple-local offset of each surviving candidate inside tuple $M_i$. It also computes $s_i = \textsc{PopCount}(B_i)$, the number of surviving candidates of $M_i$. After all tuples have produced their own $s_i$, GEM performs another exclusive scan over $\{s_i\}$ and obtains $\mathit{base}[i]$, the starting position of tuple $M_i$ in the global output buffer. Combining $\mathit{base}[i]$ and $\mathit{off}_i[j]$ immediately yields the final position of the $j$-th surviving candidate, which makes the following coalesced write possible. 

Phase 3 is therefore a pure materialization pass. For every set bit $j$ in $B_i$, GEM computes $p=\mathit{base}[i]+\mathit{off}_i[j]$, writes the surviving mapped vertex to $\mathit{child}[p]$, and records $\mathit{parent}[p]=i$ so that the new tuple can later climb back to its parent tuple $M_i$. The returned pair $(\mathit{child}, \mathit{parent})$ is exactly the new trie level for $H' = H \cup \{e\}$.

Fig.~\ref{fig:mbm} illustrates an example. In Fig.~\ref{fig:mbm}(a), a warp fetches several tuples from the trie in parallel and then processes them one tuple at a time. In Fig.~\ref{fig:mbm}(b), the warp probes the index to obtain the candidate list of each tuple. For instance, probing $v_6$ first locates $v_6$ in the index through an $O(1)$ hash lookup and returns its candidate list $\{v_1, v_a\}$. The lanes of the warp then check injectivity in parallel: since $v_1$ is already mapped (to $u_1$), only $v_a$ survives, yielding the bitmap $01$. Here the two bits are written by different lanes, so the writes are coalesced. In Fig.~\ref{fig:mbm}(c), once all tuples have been processed, an exclusive scan over the per-tuple counts produces the output positions and the total number of survivors, which determines the size of the buffer to allocate. Finally, in Fig.~\ref{fig:mbm}(d), the warp writes the surviving candidates directly from the bitmaps. For example, reading the value $2$ from the position table, the warp fetches the second vertex in the index, namely $v_7$, and all lanes consult the corresponding bitmap to test which candidates survive. Lane~\#0 reads a $0$ and stays idle, whereas lane~\#1 and \#2 read $1$ and write $v_b$ and $v_c$ to the output buffer collectively.

This organization is effective for two reasons. First, the expensive extension predicate is evaluated only once per candidate, whereas a conventional two-step output scheme repeats it in both the counting and the writing phases. Second, after the offsets have been computed, output generation becomes a batched contiguous write, which is more GPU-friendly than repeatedly reserving output slots with atomic operations. In other words, the bitmap acts as a compact execution summary that connects filtering, counting, and writing in one workflow. To support frequent memory allocation, GEM manages output buffers with a CUDA memory pool, enabling efficient reuse and reducing dynamic allocation overhead. GEM preallocates a large memory pool on the GPU and obtains buffer pointers towards the pool, avoiding repeated \texttt{cudaMalloc()} calls.

To quantify this effect, consider an intermediate result with $R$ tuples. For tuple $i$, let $c_i$ be the number of candidate-edge values returned by the $\mathit{Can}(e)$, let $s_i \le c_i$ be the number of surviving outputs, and let $w_i=\lceil c_i/32\rceil$ be the number of bitmap words. In a conventional two-step output scheme, the join predicate is evaluated once to count outputs and again to materialize them, so the expensive candidate-verification work is repeated. The total verification cost is therefore $O\!\left(2\sum_{i=1}^{R} c_i\right)$. With mask-based output materialization, the verification predicate is evaluated only once to produce the bitmap, after which the remaining work is a scan over mask words and a direct write of the surviving outputs. The total work becomes
$$
O\!\left(\sum_{i=1}^{R} c_i + \sum_{i=1}^{R} w_i + \sum_{i=1}^{R} s_i\right).
$$

Since $w_i \ll c_i$ whenever a tuple has many candidates, the optimization effectively replaces a second expensive join pass with lightweight bitwise operations and scans. The extra space overhead is $O\!\left(\sum_{i=1}^{R} w_i\right)$ words for the temporary mask.

\begin{figure*}[t]
  \centering
  \includegraphics[width=\linewidth]{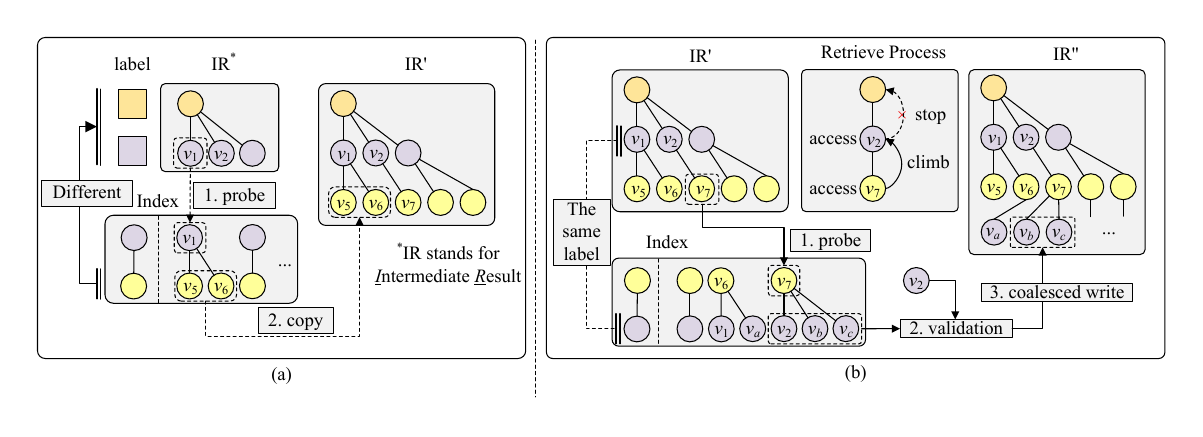}
  \caption{An example of label-aware injectivity check. (a) New vertices $v_5$ and $v_6$ are placed into IR' without checks, as their labels are not in the already-checked set. (b) $v_2, v_b$ and $v_c$ require checks, but only against the 2nd-level (purple) set. Among them, ony $v_b$ and $v_c$ are survived because $v_2$ is already mapped. }
  \label{fig:labelaware}
\end{figure*}

\noindent\textbf{\textit{Label-Aware Injectivity Check.}}
We use graph isomorphism as the matching semantics, so the mapping must be injective: two different data vertices cannot be mapped to the same query vertex. In a conventional implementation, injectivity is preserved by fully scanning the vertices that have already been mapped in the tuple during each extension. Although a single scan is inexpensive, the total cost becomes significant when there are massive intermediate tuples. Moreover, such a loop maps poorly to GPU execution, as only a small number of lanes are active while the check is being performed.

To reduce this overhead, we exploit vertex labels as a lightweight pre-check. Consider extending a partial match on substructure $H$ with a new query vertex $u'$. We first test whether the label $L(u')$ appears among the labels of the vertices already mapped in $H$. If not, injectivity violation is impossible under label-preserving matching, so once the connectivity condition $M_H[u] = M_e[u]$ holds, the candidate $M_e[u']$ can be accepted without any explicit injectivity scan. In this case, we can directly copy the corresponding range from the $\mathit{Can}(e)$ to the output buffer, thereby avoiding the overhead of explicit traversal and comparison. If the label does appear, we count how many mapped vertices are of that label and compare only against that subset, rather than against the entire tuple. In this way, we shorten the injectivity-check loop and avoid unnecessary comparisons with vertices whose labels already satisfy the injectivity. This label-aware injectivity check significantly reduces full-scan overhead and thus improves the efficiency. 

Fig.~\ref{fig:labelaware} illustrates an example. In Fig.~\ref{fig:labelaware}(a), the new query vertex carries the yellow label, which has not appeared among the mapped vertices. All of its candidates can therefore be accepted without any injectivity check, reducing the extension to a simple copy. In contrast, in Fig.~\ref{fig:labelaware}(b), the new query vertex carries the purple label, which has already appeared, so an injectivity check is required. The check, however, only needs to compare against already-mapped purple vertices rather than all mapped vertices. Hence, when retrieving the tuples from the trie, GEM climbs up only to the purple vertices and stores them in thread-local memory, while the orange vertices are never accessed. This avoids many redundant memory accesses.

More theoretically, suppose the current intermediate result has already mapped $h$ query vertices, and tuple $i$ has $c_i$ candidate extension values. In a baseline implementation, every candidate value is compared against all $h$ mapped vertices, which gives an injectivity-check cost of $O(c_i h)$ per tuple and $O\!\left(h\sum_i c_i\right)$ overall. Let $\lambda$ denote the number of already mapped query vertices whose labels are equal to the label of the newly introduced query vertex. Label-aware check reduces the comparison cost to $O(c_i \lambda)$ per tuple; only those same-label vertices can violate injectivity. When $\lambda=0$, the injectivity test is eliminated entirely; when $0<\lambda<h$, the cost is reduced by a factor of roughly $h/\lambda$; and only in the worst case $\lambda=h$ does the asymptotic complexity match the baseline. Thus the overall injectivity cost becomes $O\!\left(\lambda \sum_{i=1}^{R} c_i\right)$, with $\lambda$ typically much smaller than $h$ on label-diverse workloads.

\subsection{Ordering Strategy}
\label{sec:order}

The matching order directly affects both the search space and the peak memory footprint of intermediate results. Since finding the optimal order is NP-hard, GEM adopts a lightweight heuristic strategy. Compared with vertex ordering, edge-centric ordering can exploit richer information, including candidate-edge statistics and the distinction between extension and selection operations.

GEM follows a simple principle: execute selection operations as early as possible. A selection edge forms a loop in the already matched query subgraph and can significantly reduce intermediate results. When multiple selection edges become available simultaneously, only one can be processed first, delaying the pruning effect of the others. GEM therefore seeks an ordering that exposes selection opportunities incrementally rather than in batches.

To expose selection operations as early as possible, GEM derives the matching order from a degeneracy ordering whenever possible. In a $k$-degeneracy ordering, each newly introduced vertex has at most $k$ backward neighbors, where a degeneracy order is the sequence of vertices $\{v_1, v_2, ..., v_n\}$ and backward neighbors of a vertex $v_i$ is $\mathit{BN}(v_i)=\{v_1, v_2, ..., v_i\}$. Since one incident edge is required to introduce the vertex, at most $k-1$ backward edges can immediately become selection edges.

A smaller $k$ limits the number of simultaneously available selections and enables pruning effects to be propagated earlier. In particular, when $k=2$, each extension can introduce at most one new selection edge. This property naturally enables selections to be processed incrementally, allowing GEM to interleave extension and selection operations. In contrast, larger values of $k$ may create multiple concurrent selections, delaying some pruning opportunities. Therefore, GEM adopts a 2-degeneracy ordering whenever possible.

GEM obtains the ordering through a standard peeling process that repeatedly removes a vertex with degree at most two and then reverses the removal sequence. When the remaining query core is not 2-degenerate, GEM selects the edge with the fewest candidates as the initial edge. Afterwards, GEM repeatedly chooses the extension edge that introduces the highest-degree unmatched query vertex. Such vertices are more likely to participate in cycles and thus tend to generate future selection opportunities earlier.

Whenever selection edges are available, GEM prioritizes them over extensions. If multiple selections are available, GEM chooses the one with the fewest candidates, maximizing early pruning and reducing the computational cost of subsequent joins. In addition, when multiple extension edges remain interchangeable, GEM postpones leaf extensions because they cannot create future selection opportunities. Otherwise, GEM prefers extensions whose source vertex was introduced earlier, as earlier matching levels usually contain fewer trie nodes.

Finally, for a selected query edge, GEM chooses the matching direction that minimizes the corresponding mask length. This strategy reduces GPU memory consumption while also improving workload balance across warps. 

\subsection{Extensions to Directed and Edge-Labeled Graphs}
\label{ext}


\begin{itemize}
\item \textit{Directed Graphs}. GEM stores each undirected edge as two directed edges, thereby naturally supporting directed graphs. 
\item \textit{Edge-Labeled Graphs}. Edge labels can be treated as additional equality predicates during candidate-edge construction. The join engine remains unchanged, since it consumes only $Can(e)$. Similarly, our mask optimization is independent of the construction of $Can(e)$, and the label-aware check depends only on vertex labels. Neither of these extensions introduce runtime overhead, as they merely reduce $Can(e)$.
\item \textit{Both}. Both two properties of the graphs are orthonogal and can be taken into account without much effort as described above. 
\end{itemize}

\section{Scaling to Large Graphs}
\label{sec:scale}

GEM also supports subgraph matching on large graphs that exceed GPU memory capacity. In this setting, the primary bottleneck is not GPU throughput, but the requirement that the data graph and its auxiliary structures be resident on the device. The device memory required by an in-memory GPU execution is given by Eq.~(\ref{eq:m-full}).
\begin{equation}
  \label{eq:m-full}
  m_{\mathrm{full}} = m_{G_D} + m_{\mathrm{aux}}
\end{equation}
Here $m_{G_D}$ is the space for the data graph representation and $m_{\mathrm{aux}}$ is the space for auxiliary structures such as candidate buffers, hash tables, and temporary workspaces. Let $C_{\mathrm{GPU}}$ denote the GPU memory capacity. 
If $m_{\mathrm{full}} \le C_{\mathrm{GPU}}$,
GEM uses the in-memory mode described in Sections~\ref{sec:filter} and~\ref{subsec:join}. 
However, if $m_{\mathrm{full}} > C_{\mathrm{GPU}}$,
pure GPU execution becomes infeasible even before the join phase starts.

The key observation behind GEM's out-of-core design is that the GPU join phase does not need arbitrary access to the full data graph once $\mathit{Can}(e)$ for each query edge $e$ have been constructed. The join engine only needs $\mathit{Can}(e)$. Therefore, instead of partitioning the data graph and repeatedly moving graph fragments during the join phase, GEM switches to an out-of-core mode: it constructs the query-specific candidate-edge index in host memory and transfers only this compact index to the GPU. The downstream join evaluation remains unchanged and is still executed entirely on the GPU.

\subsection{CPU-Side Candidate-Edge Index Construction}

The out-of-core mode uses exactly the same logical $\mathit{Can}(e)$ as the in-memory mode; only their construction location changes. CPU-side parallel algorithms are adopted to efficiently build $\mathit{Can}(e)$ for all query edges.
After candidate generation, the CPU packs the result into the same hashed-trie layout to be used by the GPU join engine. For a query $G_Q$, we denote the transferred query-specific index by Eq.~(\ref{eq:index-def}).
\begin{equation}
  \label{eq:index-def}
  \mathcal{I}_{G_Q} = \left( \{ \mathit{Can}(e) \mid e \in E_{G_Q} \}, \mathcal{H}, \mathcal{O} \right),
\end{equation}
where $\{ \mathit{Can}(e) \}$ denotes the collection of candidate-edge indices for all query edges, $\mathcal{H}$ denotes the associated hash structures for fast probing, and $\mathcal{O}$ denotes the offsets and metadata required by the GPU kernels. In implementation, these components are packed into contiguous host buffers before transfer so that device allocation and host-to-device communication remain simple and predictable.

This design has two important consequences. First, the host-to-device traffic is proportional to the size of $\mathcal{I}_{G_Q}$ rather than to the size of the full data graph $G_D$. Second, this transfer is paid before the join phase begins. Once $\mathcal{I}_{G_Q}$ has been copied to the GPU, the subsequent edge-centric joins are performed entirely on the transferred index and no CPU--GPU data movement is needed anymore. In other words, large-graph execution in GEM is reduced to constructing a compact query-specific working set that fits on the GPU.

The size of $\mathcal{I}_{G_Q}$ depends on both $G_Q$ and $G_D$. For a query edge $e=\langle u, u' \rangle$, the size of $\mathit{Can}(e)$ is upper bounded by Eq.~(\ref{eq:index-size}).
\begin{equation}
  \label{eq:index-size}
  m(\mathit{Can}(e)) = O\bigl(|\mathit{Can}(u)| \cdot |\mathit{Can}(u')|\bigr)
\end{equation}

In the worst case, weakly selective queries may therefore still produce large candidate-edge indices. However, in knowledge graph querying, the targeted workload of GEM consists of small and selective queries with labels, for which most invalid vertex pairs are removed by label and neighborhood constraints before edge materialization. In this regime, the realized candidate-edge index is typically much smaller than the original graph and can be accommodated in device memory even when the full graph cannot.

\subsection{Correctness and Memory Analysis}
\label{subsec:correctness}

\noindent\textbf{\textit{Correctness.}}
We prove that the join operation is independent of the data graph once the candidate-edge index is constructed. Therefore, GPU execution in out-of-core mode is equivalent to in-memory execution and returns the subgraph matching result set correctly.

  Let $\mathcal{I}_{G_Q}$ be the candidate-edge index constructed on the CPU. 
  Then the out-of-core mode of GEM returns the match result set of $G_Q$ in $G_D$, as stated in Eq.~(\ref{eq:match-join}).
  \begin{equation}
    \label{eq:match-join}
    \mathrm{Match}(G_Q,G_D) = \mathrm{Join}(G_Q,\mathcal{I}_{G_Q}),
  \end{equation}
  where $\mathrm{Join}(G_Q,\mathcal{I}_{G_Q})$ denotes the set of complete tuples output by the GPU join engine.

  Soundness follows from the fact that every output tuple is generated only through extension and selection steps that enforce label consistency, edge consistency, and injectivity. Therefore, every reported tuple is a valid subgraph isomorphism from $G_Q$ to $G_D$.

  For completeness, consider any match $M_i$ of $G_Q$ in $G_D$. Since LDF and NLF are necessary-condition filters, every data vertex and data edge used by $M_i$ survives candidate generation and is therefore represented in $\mathcal{I}_{G_Q}$. The out-of-core mode then applies the same extension and selection operators as the in-memory mode to this index. Therefore, by induction on the processed query edges, the partial assignment induced by $M_i$ survives every join step and is eventually emitted as a complete match. Hence, the out-of-core mode is exact.

\noindent\textbf{\textit{Memory Analysis.}}
Compared with pure GPU execution, the out-of-core mode replaces full-graph residency with index residency. Let $m_{\mathrm{IR}}$ denote the device memory required for intermediate results during join. Then the device-side memory demand of a pure in-memory GPU method is as Eq.~(\ref{eq:m-pure}),
\begin{equation}
  \label{eq:m-pure}
  m_{\mathrm{pure}} = m_{G_D} + m_{\mathrm{aux}} + m_{\mathrm{IR}},
\end{equation}
whereas the device-side memory demand of GEM in out-of-core mode is given by Eq.~(\ref{eq:m-gem}).
\begin{equation}
  \label{eq:m-gem}
  m_{\mathrm{GEM}} = m(\mathcal{I}_{G_Q}) + m_{\mathrm{IR}}
\end{equation}

Hence, whenever Eq.~(\ref{eq:m-condition}) holds,
\begin{equation}
  \label{eq:m-condition}
  m_{G_D} + m_{\mathrm{aux}} > C_{\mathrm{GPU}}
  \quad \text{and} \quad
  m(\mathcal{I}_{G_Q}) + m_{\mathrm{IR}} \le C_{\mathrm{GPU}},
\end{equation}
a pure GPU method is infeasible, while GEM remains executable. This is the core scalability advantage of our design: it enables GPU-based subgraph matching beyond device memory capacity by replacing the full graph with a compact query-specific index.

To characterize the degree of reduction, we define the index-to-graph ratio in Eq.~(\ref{eq:rho}).
\begin{equation}
  \label{eq:rho}
  \rho_{G_Q} = \frac{m(\mathcal{I}_{G_Q})}{m_{G_D}}
\end{equation}
GEM is most effective when $\rho_{G_Q} \ll 1$, which is exactly the case for the small query workloads targeted in this paper. In this regime, the GPU stores only the query-relevant candidate-edge index and the evolving intermediate results, rather than the entire data graph. In our experiments, we observe that $\rho_{G_Q}$ is at most 0.11. 

\subsection{Applicability and Limitations}



We extend GEM to support out-of-core execution, but we
do not claim that it is a general solution for arbitrary subgraph
query. Recall that in production workloads, query sizes tend to be relative small, and we design GEM to speed up such compact but real queries. GEM is not devised for excessively large queries and may hit the bottleneck. The limitation can be mitigated by switching to other compatible methods according to label
space, query graph size and query graph
density. This is beyond the scope of this paper.

\section{Experiments}
\label{sec:experiments}

In this section, we evaluate GEM to test our optimizations. The experiments are designed to answer three questions: 
(1) how competitive the framework with the optimizations when the workload fits in device memory is; 
(2) how effective the out-of-core execution is with only one-time CPU--GPU data transfer; 
(3) how much the proposed optimizations contribute to performance. 
We compare against state-of-the-art GPU-based subgraph matching systems and report runtime as the metric. The public repository of GEM is available at: \url{https://github.com/Seungsu-J/GEM}.

\begin{table}[b]
  \caption{Dataset statistics.}
  \label{tab:datasets}
  \small
  \setlength{\tabcolsep}{4pt}
  \centering
  \begin{tabular}{lrrr}
    \toprule
    Dataset & \#Vertices & \#Edges & Avg. Degree \\
    \midrule
    Amazon & 334,863 & 925,872 & 5.52 \\
    DBLP & 317,080 & 1,049,866 & 6.62 \\
    GitHub & 37,700 & 289,003 & 15.33 \\
    Gowalla & 196,591 & 950,327 & 9.67 \\
    Patents & 3,774,768 & 16,518,948 & 8.75 \\
    LiveJournal & 3,997,962 & 34,681,189 & 17.35 \\
    YouTube & 1,134,890 & 2,987,624 & 5.27 \\
    datagen-9\_0-fb & 12,857,671 & 1,049,527,225 & 163.25 \\
    Wikidata & 818,345,381 & 4,766,374,392 & 11.65 \\
    \bottomrule
  \end{tabular}
\end{table}
\subsection{Experimental Setup}

\noindent\textbf{\textit{Hardware and Software Environment.}}
We evaluate all algorithms on a machine equipped with an Intel Xeon Gold 8326 CPU, 755GB of DDR4 main memory, and an NVIDIA A6000 GPU with 48GB of memory. GEM is implemented in CUDA C++. All algorithms are compiled with the \texttt{-O3} optimization flag using CUDA 12.4 and gcc 11.3, and tested on Ubuntu 22.04 LTS x64.

\noindent\textbf{\textit{Datasets.}}
We use both real-world and synthetic datasets to evaluate GEM. For in-memory evaluation, we use Amazon, DBLP, GitHub, Gowalla, Patents, LiveJournal, and YouTube. For out-of-core evaluation, we use datagen-9\_0-fb, a synthetic graph from the LDBC benchmark, and a dump of real-world Wikidata. Detailed dataset statistics are shown in Table~\ref{tab:datasets}.

Query graphs are generated by randomly sampling subgraphs from the data graph. For each data graph, we generate 50 query graphs with 3 to 6 vertices. For Wikidata, we construct query graphs from WDQL, a published set of real user queries. Datasets obtained from SNAP and LDBC do not have original labels, so we set 16 labels uniformly for all datasets except Wikidata, which has its own label set.

\begin{figure}[t]
  \centering
  \includegraphics[width=\linewidth]{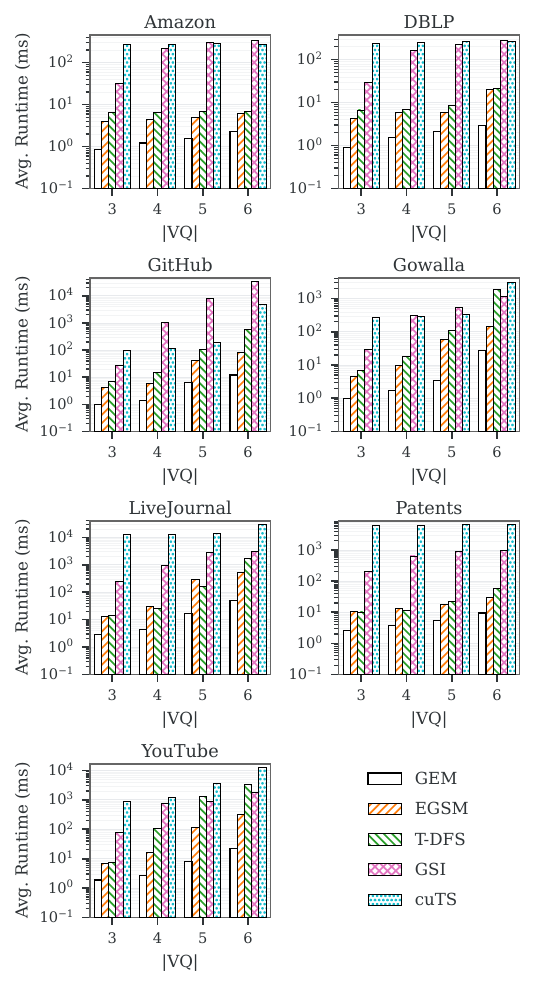}
  \caption{Overall comparison with different baseline methods in the in-memory setting.}
  \label{compare-overall}
\end{figure}

\begin{table}[t]
  \centering
  \caption{GEM against EGSM on GitHub for larger queries. Speedups are geometric means of the per-query ratios.}
  \label{tab:large-vq}
  \small
  \begin{tabular}{c ccc}
    \toprule
    $|V_Q|$ & GEM (ms) & EGSM (ms) & Speedup \\
    \midrule
    7 & 48.3  & 230.6  & $5.94\times$ \\
    8 & 138.9 & 224.8  & $1.88\times$ \\
    9 & 220.6 & 3135.3 & $9.42\times$ \\
    \bottomrule
  \end{tabular}
\end{table}

\subsection{In-Memory Matching}
We first evaluate the overall performance in the in-memory setting, where the full data graph and the candidate-edge index both fit in device memory.

We compare GEM with representative GPU baselines of three categories: the DFS-based T-DFS~\cite{TDFS}, the BFS-based GSI~\cite{GSI}, and the BFS-DFS hybrid methods cuTS~\cite{cuTS} and EGSM~\cite{EGSM}. 
Figure~\ref{compare-overall} reports the average runtime. GEM consistently outperforms all baselines across all 28 in-memory settings, because its edge-centric join pipeline highly utilizes GPU parallelism for the efficiency while avoiding the control divergence of DFS and the redundant memory access overheads of conventional BFS methods. 

The per-baseline gaps reflect these bottlenecks. GEM is $24.1\times$ faster than T-DFS on average (3.11$\times$ to $163.4\times$), as its DFS exploration cannot fully expose GPU parallelism for small queries; $279.5\times$ faster than GSI (26.87$\times$ to $2851.2\times$), as GSI loses its advantages when edges are unlabeled; and $688.4\times$ faster than cuTS (30.26$\times$ to $4390.3\times$). EGSM is the closest baseline, yet GEM still leads by $6.3\times$ on average (2.68$\times$ to $16.9\times$), showing that hybrid execution only partially mitigates these overheads.

For completeness, we probe the limit of GEM beyond our target query size. As Table~\ref{tab:large-vq} shows, GEM outperforms EGSM at $|V_Q|=7,8,9$. Note that GEM completes only $50\%$ of the $|V_Q|=9$ queries due to Out-Of-Memory (OOM) failures. So the table covers the queries that both systems complete.

\begin{figure}
  \centering
  \includegraphics[width=\linewidth]{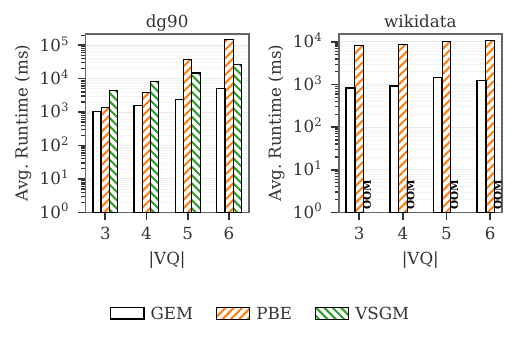}
  \caption{Average runtime on the large dg90 and Wikidata graphs.}
  \label{fig:scalability}
\end{figure}
\vspace{-2mm}

\begin{table}
  \caption{Index-to-graph ratio $\rho_{G_Q}$.}
  \label{tab:rho}
  \small
  \setlength{\tabcolsep}{4pt}
  \centering
  \begin{tabular}{l c r r r}
    \toprule
    Dataset & $|V_Q|$ & Index avg. (MB) & $\rho_{G_Q}$ avg. & $\rho_{G_Q}$ max. \\
    \midrule
    \multirow{4}{*}{\shortstack[l]{dg90\\(8.15\,GB)}}
      & 3   & 203.20 & $2.38\%$  & $2.39\%$  \\
      & 4   & 465.12 & $5.44\%$  & $9.16\%$  \\
      & 5   & 714.98 & $8.36\%$  & $10.27\%$ \\
      & 6   & 840.38 & $9.83\%$  & $10.66\%$ \\
      & all & ---    & $6.50\%$  & $10.66\%$ \\
    \midrule
    \multirow{5}{*}{\shortstack[l]{Wikidata\\(47.7\,GB)}}
      & 3   & 0.3116 & $6.1\times10^{-4}\%$ & $2.2\times10^{-2}\%$ \\
      & 4   & 0.0015 & ${<}10^{-5}\%$       & $10^{-5}\%$ \\
      & 5   & 0.0040 & $10^{-5}\%$          & $10^{-5}\%$ \\
      & 6   & 0.0049 & $10^{-5}\%$          & $10^{-5}\%$ \\
      & all & ---    & $4.9\times10^{-4}\%$ & $2.2\times10^{-2}\%$ \\
    \bottomrule
  \end{tabular}
\end{table}

\subsection{Scalability on Large Graphs}

We next evaluate GEM on large graphs that exceed GPU memory capacity using two large datasets: the LDBC datagen-9\_0-fb (dg90) synthetic graph, and a real-world Wikidata graph. We compare against PBE~\cite{PBE} and VSGM~\cite{VSGM} on these two datasets. PBE and VSGM process unlabeled graphs by default, so we add label recognition to produce correct answers. Note that we do not compare with CPU-based methods even if we target small queries as PBE has shown superior performance against representative CPU methods such as CFL~\cite{CFL} by over 3 orders of magnitude. Figure~\ref{fig:scalability} reports the average runtime on both datasets.

On dg90, GEM consistently achieves the lowest runtime. GEM is 12.12$\times$ faster than PBE on average (1.29$\times$ to 29.11$\times$) and 5.34$\times$ faster than VSGM on average (4.32$\times$ to 6.13$\times$). 
Both baselines pay rising scalability overhead as queries grow---PBE from cross-partition coordination and VSGM from view transfer---whereas GEM builds a candidate-edge index once and keeps the join on the GPU.

The same trend holds on Wikidata, where GEM achieves a $9.50\times$ weighted speedup over PBE. When it comes to the real-world workload, the queries usually become selective due to numerous labels. Here most of GEM's cost lies in filtering and index construction while the join time is negligible, so even on a large real labeled KG, GEM avoids the repeated communication of scalable baselines by transferring only the compact index instead of the full graph. VSGM fails due to an OOM error when processing this scale of graph.

Table~\ref{tab:rho} reports the index-to-graph ratio $\rho_{G_Q}$ (Eq.~(\ref{eq:rho})) on both large graphs. In every setting the candidate-edge index is far smaller than the data graph, so $\rho_{G_Q}\ll 1$ holds throughout, confirming the assumption behind GEM's scalability. The index stays small because queries are small and selective in the workloads. Furthermore, the index is small enough that the CPU--GPU communication overhead is tolerable. 



\begin{figure}[!tb]
  \centering
  \includegraphics[width=\columnwidth]{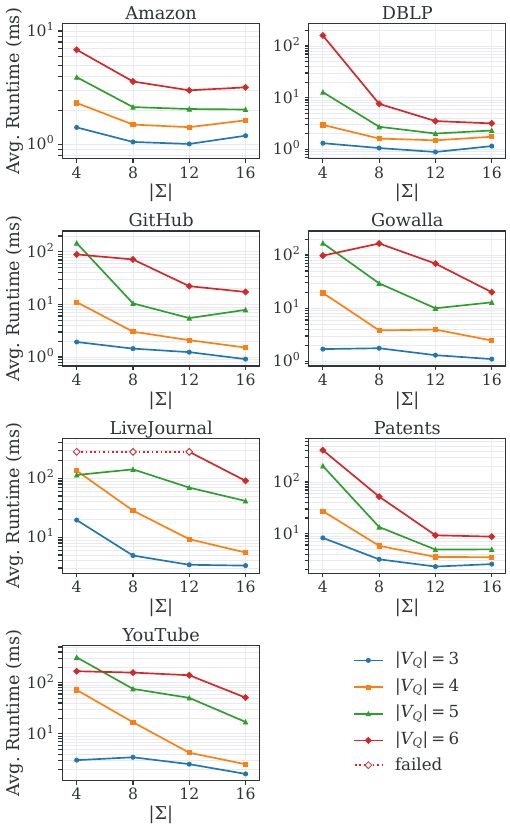}
  \caption{Average runtime on various $|\Sigma|$ settings.}
  \label{fig:vary-label}
\end{figure}

\begin{table}[t]
  \centering
  \caption{Geometric mean speedup of GEM over EGSM on various $|\Sigma|$ settings on GitHub dataset.}
  \label{tab:vary-label-speedup}
  \small
  \begin{tabular}{c cccc}
    \toprule
    & \multicolumn{4}{c}{$|V_Q|$} \\
    \cmidrule(lr){2-5}
    $|\Sigma|$ & 3 & 4 & 5 & 6 \\
    \midrule
    $4$  & $7.96$ & $12.29$ & $2.64$ & $22.79$ \\
    $8$  & $6.95$ & $4.78$  & $8.65$ & $5.40$ \\
    $12$ & $7.31$ & $4.79$  & $4.48$ & $5.58$ \\
    $16$ & $4.46$ & $3.47$  & $2.52$ & $3.41$ \\
    \bottomrule
  \end{tabular}
\end{table}

\subsection{Varying on Label Set Size}

We evaluate the effect of label set size $|\Sigma|$ by randomly assigning 4, 8, 12, and 16 labels to the data and query graphs, reporting the average runtime. As shown in Figure~\ref{fig:vary-label}, runtime decreases as $|\Sigma|$ grows: more labels impose more selective constraints that prune partial matches, while scarce labels admit larger candidate sets and inflate both runtime and memory consumption, especially for large queries. Consequently, the performance gap becomes more pronounced when $|\Sigma|$ is small, where the matching process must explore substantially more candidates. The gain gradually saturates once the label set becomes sufficiently large, since additional labels no longer provide meaningful reductions in candidate cardinality. Note that GEM is primarily optimized for small-query workloads, which are prevalent in real-world applications. Therefore, we report \textit{failed} for several large-query configurations due to excessive memory demand, although these cases can still be handled by latest compatible methods.

We further check whether GEM keeps its advantage when labels are less selective. Table~\ref{tab:vary-label-speedup} reports the speedup over EGSM on the dataset GitHub, where GEM outperforms EGSM in all 16 configurations, ranging from $2.52\times$ to $22.79\times$. The margin is generally significant for small $|\Sigma|$, since weak label constraints inflate the candidate sets that the GEM must enumerate, whereas GEM's edge-centric join keeps the extra work on the GPU. This extensive evaluation reveals that GEM utilizes the label constraint well so it achieves better performance than existing methods on labeled graphs.

\begin{table}[t]
  \centering
  \caption{Ablation study.}
  \label{tab:ablation}
  \scriptsize
  \setlength{\tabcolsep}{2.5pt}
  \begin{tabular}{c c ccccccc c}
    \toprule
    & & \multicolumn{7}{c}{Dataset} & \\
    \cmidrule(lr){3-9}
    $|\Sigma|$ & $|V_Q|$ & Amz. & DBLP & GitH. & Gow. & LiveJ. & Pat. & YouT. & \textbf{Geomean} \\
    \midrule
    \multicolumn{10}{l}{\textit{(a) Mask-based output materialization}} \\
    \multirow{4}{*}{$16$}
      & 3 & 17.33 & 19.07 & 0.99 & 2.32 & 1.50 & 1.11 & 1.75 & \textbf{3.00} \\
      & 4 &  6.11 &  1.86 & 1.23 & 2.55 & 7.24 & 1.18 & 1.81 & \textbf{2.46} \\
      & 5 & 20.57 & 26.43 & 2.52 & 2.62 & 2.38 & 1.08 & 1.46 & \textbf{3.89} \\
      & 6 & 18.68 & 15.21 & 0.97 & 3.81 & 3.29 & 1.07 & 4.87 & \textbf{4.06} \\
    \midrule
    \multicolumn{10}{l}{\textit{(b) Label-aware injectivity check}} \\
    \multirow{4}{*}{$8$}
      & 3 & 0.98 & 1.02 & 0.59 & 0.72 & 1.54 & 1.33 & 0.65 & \textbf{0.92} \\
      & 4 & 1.08 & 1.09 & 0.92 & 1.22 & 2.16 & 1.53 & 2.16 & \textbf{1.38} \\
      & 5 & 1.05 & 1.28 & 1.54 & 1.80 & 2.10 & 1.91 & 2.59 & \textbf{1.69} \\
      & 6 & 1.01 & 1.60 & 2.40 & 1.78 & --   & 2.18 & 1.91 & \textbf{1.75} \\
    \cmidrule(lr){1-10}
    \multirow{4}{*}{$16$}
      & 3 & 0.75 & 0.75 & 0.73 & 0.73 & 1.01 & 0.81 & 0.81 & \textbf{0.79} \\
      & 4 & 0.62 & 0.66 & 0.78 & 1.00 & 1.49 & 0.88 & 1.33 & \textbf{0.92} \\
      & 5 & 0.59 & 0.66 & 1.96 & 1.10 & 2.61 & 0.94 & 4.98 & \textbf{1.40} \\
      & 6 & 0.61 & 0.82 & 2.62 & 2.78 & 2.92 & 1.46 & 2.38 & \textbf{1.67} \\
    \bottomrule
  \end{tabular}
\end{table}

\subsection{Ablation Studies}
We next quantify the contribution of two optimizations: mask-based output materialization and label-aware injectivity check. In Table~\ref{tab:ablation}, each cell is the \textbf{speedup} of the optimization over its baseline; panel~(a) compares mask-based against two-step materialization, and panel~(b) compares label-aware against label-unaware check. ``Geomean'' is the geometric mean over the seven datasets, and ``--'' marks settings with too few completed runs.

\subsubsection{Mask-Based Output Materialization}
\label{sec:opt-mask-output}

We compare mask-based output materialization with a conventional two-step design. As analyzed in Section~\ref{subsubsec:two-step-output}, avoiding the second probe in favor of lightweight bitmap scans and contiguous writes better matches GPU execution. Gains are largest on datasets with larger candidate ranges or less selective joins (e.g., Amazon, DBLP); on a few small-query cases (GitHub at $|V_Q|=3,6$) the baseline's second pass is already cheap, so the bitmap overhead roughly offsets the benefit.

\subsubsection{Label-Aware Injectivity Check}
\label{sec:opt-label-injectivity}

We compare label-aware injectivity check with a baseline that performs a full-scan. Panel~(b) of Table~\ref{tab:ablation} shows the speedup growing monotonically with query size: the geometric mean rises from $0.92\times$ to $1.75\times$ for $|\Sigma|=8$ and from $0.79\times$ to $1.67\times$ for $|\Sigma|=16$. The gain is larger for the smaller label set, as when there is a higher chance that label duplication occurs, label pruning pays off more often; at $|\Sigma|=16$ it dominates only from $|V_Q|=5$ on because the cost is higher than the benefit. To avoid this, an initial global label check can be conducted to tell if each label is unique. If so, then no label-aware injectivity check is needed. This confirms that the optimization helps most as injectivity check grows more expensive, since label information avoids many unnecessary duplicate comparisons.

\subsection{Kernel-Level Profiling}
\label{sec:profiling}

\begin{table}[t]
  \centering
  \caption{Kernel-level profiling.}
  \label{tab:profile}
  \scriptsize
  \setlength{\tabcolsep}{3pt}
  \begin{tabular}{l c cc c c c c}
    \toprule
    \multirow{2}{*}{Kernel} & \multirow{2}{*}{Calls} & \multicolumn{2}{c}{Time (\%)} & Reg. & Blk. & Occ. & DRAM \\
    \cmidrule(lr){3-4}
     & & $Q_1$ & $Q_2$ & /thr. & /SM & (\%) & (\%) \\
    \midrule
    Filtering           & 1  & 6.9  & 3.2  & 37 & 6 & 59.0 & 3.1 \\
    Index build         & 4  & 6.6  & 0.2  & 28 & 8 & 36.3 & 0.2 \\
    First join: count   & 8  & 23.1 & 1.0  & 26 & 8 & 65.8 & 0.5 \\
    First join: write   & 8  & 20.8 & 0.9  & 32 & 8 & 27.0 & 0.6 \\
    Join: count         & 4  & 10.5 & 39.5 & 34 & 6 & 96.9 & 79.5 \\
    Join: write         & 3  & 10.7 & 29.3 & 32 & 8 & 72.3 & 50.9 \\
    Prefix scan         & 38 & 16.1 & 25.6 & 74 & 6 & 44.8 & 83.3 \\
    Others              & 17 & 5.4  & 0.3  & $\le34$ & $\ge6$ & -- & $<2$ \\
    \bottomrule
  \end{tabular}
\end{table}

We finally profile GEM with Nsight Compute and Nsight Systems on a light query ($Q_1$) and a heavy query ($Q_2$). As Table~\ref{tab:profile} shows, all kernels share one fixed launch geometry of $504$ blocks of $256$ threads that is independent of the query and the dataset, and the join step takes $84.2\%$ of the GPU kernel time on $Q_1$ and $96.4\%$ on $Q_2$, so GEM spends nearly all of its time on the join once the workload grows. Its join kernels reach up to $96.9\%$ achieved occupancy and $79.5\%$ of peak DRAM throughput while issuing no global atomic or reduction request, which shows that the mask-based design turns matching into a bandwidth-bound streaming workload instead of one limited by occupancy or register pressure.

\section{Conclusion}
\label{sec:conclusion}



In this paper, we revisit BFS-based subgraph matching on GPUs. 
Motivated by the observation that real-world query graph are typically small, we think the memory is no longer the primary bottleneck, and thus more space can be consumed for higher efficiency. 
We therefore propose GEM which reduces redundant memory accesses through a mask-based output materialization policy and label-aware injectivity check. 
To support large data graphs, GEM further derives a pruning-prioritized matching order from the reversed $k$-degeneracy sequence and employs compact candidate-edge indices, allowing the same join operation in both in-memory and out-of-core settings. Extensive experiments demonstrate that GEM outperforms state-of-the-art GPU baselines in both in memory and out-of-core settings.


\section*{Acknowledgment}

This work is supported by the National Key R\&D Program of China (2023YFB4503600), the National Natural Science Foundation of China (62572139), and the Guangdong Basic and Applied Basic Research Foundation (2026A1515010459). 

\section*{AI-generated content acknowledgement}
The authors confirm that no AI-generated content was used in the creation of this manuscript. All text, figures, and tables were entirely generated by the authors.

\bibliographystyle{IEEEtran}
\bibliography{refs}

\end{document}